\documentclass{article}

\usepackage{arxiv}

\usepackage[T1]{fontenc}
\usepackage{hyperref}
\usepackage{url}
\usepackage{booktabs}
\usepackage{amsmath}
\usepackage{microtype}
\usepackage{graphicx}
\usepackage{natbib}

\title{One Session or Many? Comparing How LLM Agents Search Code for Specification Violations}

\author{
	Lev Zyurikov \\
	ITMO University \\
    Saint-Petersburg, Russia 
	\And
	Maria Khodorchenko \\
	ITMO University \\
    Saint-Petersburg, Russia 
}

\renewcommand{\shorttitle}{One Session or Many?}

\hypersetup{
	pdftitle={One Session or Many? Comparing How LLM Agents Search Code for Specification Violations},
	pdfauthor={Lev Zyurikov, Maria Khodorchenko},
}

\begin{document}
\maketitle
\begin{abstract}
A software specification describes in natural language what a program should do and how it is built, from user scenarios and functional requirements to interfaces and architecture. Checking code against such a document differs from reviewing a pull request. A pull request comes with a diff that shows which code to read, while an automated reviewer that receives a specification and a repository has to find the relevant source files and tests for each requirement on its own. We build an LLM reviewer agent for this task and compare six workflows, each a different configuration of its pipeline. The agent extracts requirements from the specification and looks for violations in the code, either in one tool-using LLM session for all requirements or in separate sessions for groups of requirements formed by a planner. Optional stages rewrite requirements as acceptance criteria, add a code-aware mapper that points each requirement to the code worth inspecting, and add a critic that re-checks candidate findings without seeing the target issue. We evaluate the agent on 87 SWE-bench instances from six Python projects whose specifications cover the behavior broken by a historical issue, and an LLM judge decides whether a review finds that issue. Separate sessions per requirement group found the issue in 26 of 87 instances, against 18 for a single session, and left the fewest reviews incomplete, at the highest token cost. The mapper cut token use by about a fifth and the critic removed 11 to 21\% of candidate findings, with no significant change in detection. The six workflows found partly different issues and together covered 34 of 87. On the current versions of the projects, which the specifications describe, the agent never reported the fixed issues and produced 82\% fewer findings.
\end{abstract}

\section{Introduction}
Most automated code reviewers judge code by general standards of correctness rather than by a description of what the program should do. Static analyzers and LLM auditing agents look for defects that can be recognized from the code alone, such as null dereferences or memory leaks \citep{guo2025repoaudit}. Models that review pull requests add the context of a change: the diff defines what to review, and the rest of the repository shows how the changed code is used \citep{li2022codereviewer}. Benchmarks such as SWE-PRBench and CR-Bench evaluate review in this setting \citep{kumar2026sweprbench,pereira2026crbench}. A different task appears when a project has a written specification, for example when code is generated or maintained against a written contract. The reviewer then receives the specification and the repository and has to find code that contradicts the stated requirements. No diff limits the scope, so the reviewer has to decide for each requirement which code and tests to inspect.

Checking code against a specification is a language problem as much as a code problem. An automated reviewer has to extract obligations and their exceptions from the text, interpret their scope, and support every reported violation with code it has actually read. For example, a requirement on which weather inputs a method needs can only be checked by following the validation code and the paths that later read those inputs. A style warning or a pointer to the right file does not show that the reviewer understood which behavior is broken.

An LLM agent can inspect a repository through tools that search and read files, but its investigation is limited by the context window and by the number of model calls. We call one LLM dialogue in which the agent reads code through such tools a \emph{session}. A single session that receives every requirement sees the whole specification at once, but early discoveries can take most of its attention. Separate sessions for groups of requirements make one session responsible for each requirement and can improve coverage, at the cost of repeated context and more calls. Acceptance criteria, which restate a requirement as concrete conditions and expected outcomes, can make the requirement easier to check, or draw attention away from its original wording. A critic, a stage that re-checks every candidate finding before the report, can remove weak and duplicate candidates, but it can also remove the only candidate that matches a real issue. Our working hypothesis is that an explicit search, where requirements are extracted, turned into checkable conditions, and assigned to separate sessions, finds more substantive violations than a single pass over the specification. We test which of these stages help and what each of them costs.

We address three questions. First, how do the organization of the search (one session or separate sessions), the guidance given before the search, and the critic change how often the agent finds a known historical issue and how often it completes the review? Second, how does an existing reviewer with a different design, the role-based Open Code Review, perform on the same task? Third, how stable are the judgments when the reviewed version of the code or the wording of the specification changes?

We evaluate the agent on 87 SWE-bench instances whose specifications cover the behavior broken by the historical issue. Separate sessions per requirement group (the Partitioned workflow) found the historical issue in 26 instances against 18 for a single session (Direct) and left the fewest reviews incomplete, while using the most tokens. A code-aware mapper, which points each requirement to the code worth inspecting, reduced token use by 21\% to 24\%, and the critic removed 11\% to 21\% of candidate findings, without a significant change in detection. Different workflows found partly different issues, and together they found 34. Our contributions are a reviewer agent that maps natural-language requirements to code evidence through explicit stages that can be switched on and off; a paired comparison of six workflows that reports incomplete reviews and token use next to detection; and checks of how the results change with the code version and with edits of the specification.

\section{Related Work}
Our work lies between benchmarks for finding bugs in whole repositories and methods that check code against requirements. SWE-bench gives an agent an issue description and evaluates its patch \citep{jimenez2024swebench}. Active-SWE and SWE-sweep ask agents to find and fix bugs without an issue report \citep{li2026active,lieret2026sweep}. Codit-Bench is the closest to our setting \citep{feng2026codit}. It withholds the issue, supplies a behavioral specification and a call graph, and checks whether the evaluated model identifies the faulty functions and explains the failure. The benchmark locates the faulty functions from the original issue and its fixing pull request and builds the call graph backward from them, so the faulty functions are always among the candidates and predictions are restricted to the graph. Its specification is then drafted from the fixed code for the functions in that graph, and each requirement is checked to distinguish the buggy and the fixed version. Knowledge of the target bug therefore shapes both where the model looks and which behavior it checks. Our specifications are also written after the fact, but they describe the whole project, our reviewer agent receives only a hint naming the module under review and chooses which code to inspect, and our screening, an LLM check made before the experiment, only confirms that the specification mentions the relevant behavior. Detection rates in the two settings are not directly comparable.

To guide inspection, \citet{zhou2026static} extract verifiable rules from requirements, and RFCAudit traces protocol rules through related functions and data structures \citep{zheng2025rfcaudit}. Outside code, SlideGuard checks presentation materials against expert-defined criteria and returns structured issues with justifications \citep{butakov2026slideguard}. We compare acceptance criteria derived from the specification alone with guidance from a mapper that inspects code through OpenHands \citep{wang2025openhands} and suggests where to look.

SGCR splits long specifications among parallel LLM reviewers and measures how often developers adopt their suggestions \citep{wang2025sgcr}. OpenCodeReview splits the work by file \citep{li2026opencodereview}, and Open Code Review (OCR), our external baseline, gives agents engineering roles such as principal and quality reviewer \citep{marxocr}. In our partitioned workflows a requirement can be shown to several groups as context, but only the group that owns it can report its violation. A group can therefore take into account exceptions stated in requirements owned by other groups. Adversarial Review uses a critic to challenge findings before a coding agent edits the implementation \citep{qiu2026adversarial}. We instead measure the critic directly: we run the same instances with and without it and track which matching findings it keeps and which it removes. Controlled comparisons of agent configurations on a fixed backbone model show that adding tools or procedural instructions does not give a uniform benefit \citep{gabbasov2026agents}. Our experiments that add or remove the mapper and the critic ask the same question for specification-guided review.

\section{The Reviewer Agent}
\label{sec:pipeline}
\begin{figure}[t]
\centering
\includegraphics[width=\textwidth]{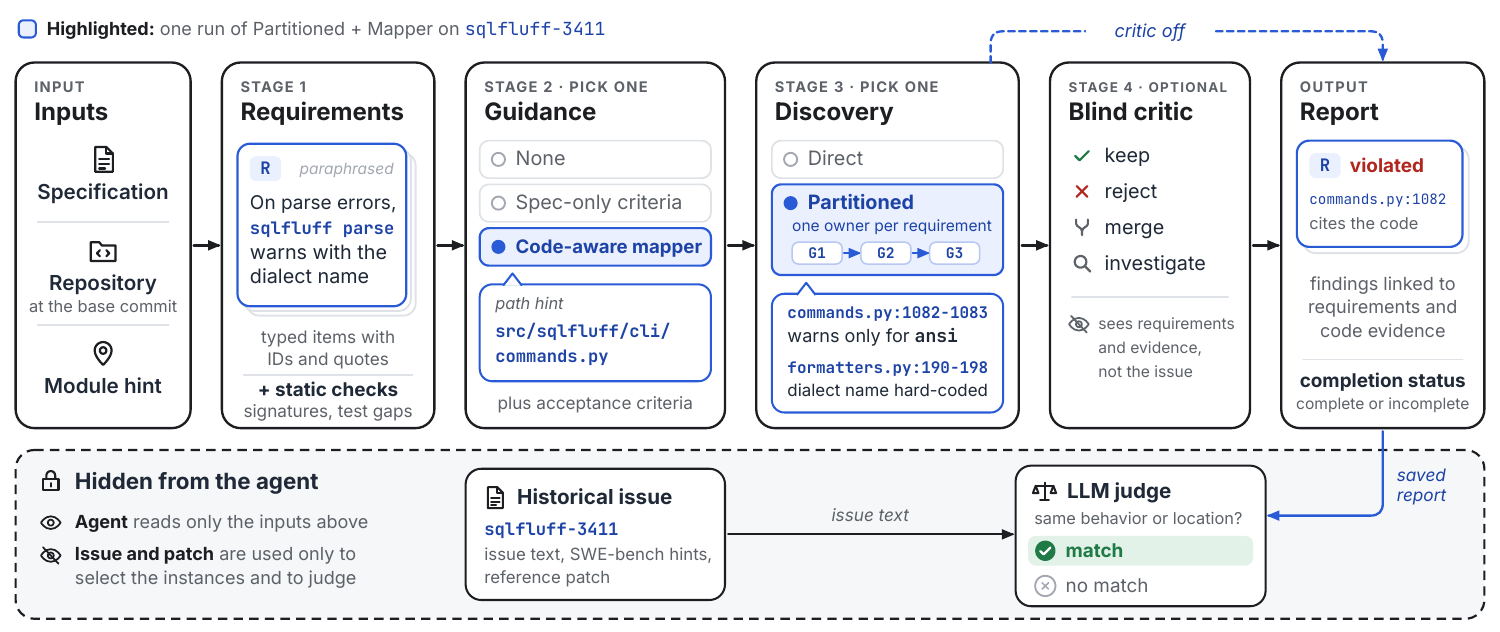}
\caption{Pipeline of the reviewer agent. The agent receives a specification, the repository at the base commit of the historical issue, and a hint naming the module under review. Each workflow chooses one guidance option and one discovery mode and turns the critic on or off; the dashed arrow bypasses the critic. Highlighted elements show one Partitioned + Mapper run on \texttt{sqlfluff-3411}, discussed in Section~\ref{sec:results}. The historical issue is hidden from the agent and is used only to select the instances and to judge the saved reports.}
\label{fig:workflow}
\end{figure}

Figure~\ref{fig:workflow} shows the pipeline of the reviewer agent. Its stages run one after another as nodes of a graph. Each optional stage has an explicit switch, and every review has a fixed limit on model calls. Outside the experiments the agent can also use earlier reports and a source diff to decide what to revisit. The experiments disable this: every review runs from scratch, without earlier reports and without additional search rounds after the critic.

The agent first locates the module named in the hint, lists its source and test files, and builds an index of declarations with their line ranges. It then extracts requirements from the specification as typed items, each with a stable ID, a statement, and a reference or quote from the specification. Deterministic checks, which do not call the model, add signals such as signature mismatches and gaps in the test suite, and the search can use a bounded number of these signals. All later stages read code through read-only tools over the same set of files. An evidence gate, a check applied to every finding, requires the finding to cite code the agent has read, and a claim that something is missing must state where the agent looked.

Before the search, an optional guidance stage makes each requirement easier to check. It comes in two forms. Specification-only guidance turns a requirement into acceptance criteria, that is, checkable conditions and expected outcomes, each supported by the specification text. It is generated from the specification and the extracted requirements alone. The code-aware mapper also reads the source and test files and returns, for each requirement, the code locations to inspect together with acceptance criteria tied to that code. In both cases the original requirement remains the reference for what counts as a violation, and the search may inspect other code. The first form only rewrites the requirement, while the second also changes where the agent looks.

We call the stage that searches the code for violations \emph{discovery}. It runs in one of two modes. Direct discovery gives the full list of requirements to a single session. Partitioned discovery first asks a planner, a separate LLM call, to split the requirements into groups. Each group owns some requirements, can receive others as context only, and gets suggested file paths. A validation step checks that every requirement has exactly one owner and that groups respect size limits; if the plan is invalid or missing, a deterministic rule splits the requirements into fixed-size groups instead. The groups then run one after another, each in its own session over the same files. A finding must cite a requirement owned by its group, and this ownership also decides which group a finding belongs to when duplicates are merged. In both modes, the agent is asked to finish the session when it approaches its turn limit and to list the requirements it has not checked. These requirements are kept as open investigation requests and can make the review incomplete.

After discovery, an optional critic re-checks the candidate findings. We call it blind because, like the rest of the agent, it does not see the historical issue or the reference patch: it receives only the original requirements and the candidates with their evidence. For each candidate it chooses one of four actions: keep, reject, merge with another candidate, or investigate by reading more code. Investigations have their own call limit, and an investigated candidate enters the final report only if the code read during the investigation shows a substantive violation. The final report lists structured findings, each linked to the requirement it violates, and the agent also saves a separate record of the run. A saved report can still be marked incomplete, for example when the review reaches its call limit.

\section{Experimental Setup}
\label{sec:design}
We use the development split of SWE-bench, which contains 225 instances from six Python projects. Each instance pairs a historical GitHub issue with the pull request that fixed it and the base commit before the fix. We call the historical issue of an instance its \emph{target}. The specifications were generated by an LLM from the latest version of each repository, one per module. Each consists of a feature description with user stories, numbered requirements, and success criteria, an implementation plan with the project structure and technical decisions, and a task list. Because they describe the latest version, a historical bug is not documented as intended behavior. A fixed mapping assigns one specification to each instance.

Before the experiment, a separate LLM screen, which saw the historical issue, judged whether the assigned specification mentions the behavior broken by the issue. We kept the 87 instances that passed this screen (Appendix~\ref{app:cohort}). They cover 85 distinct issues, because two issues were each fixed by two pull requests and appear in SWE-bench twice. The screen defines the population of the study, so neither the share of suitable specifications nor the detection rates generalize to the full benchmark. In every workflow the agent saw the source and tests at the base commit, the assigned specification, and the module hint. The issue text, the issue comments that SWE-bench provides as hints, and the reference patch never entered its prompts. The specifications and the screen can still carry knowledge of the target, especially because the specifications describe later versions of the code.

\begin{table}[t]
\caption{The six workflows. Guidance is the optional stage before discovery: specification-only acceptance criteria (Criteria in workflow names) or the code-aware mapper, which adds code locations to inspect (Mapper). Direct discovery checks all requirements in one session, and partitioned discovery runs a separate session for each group of requirements formed by the planner.}
\label{tab:arms}
\centering\small
\begin{tabular}{@{}llll@{}}
\toprule
Workflow & Guidance & Discovery & Blind critic \\
\midrule
Direct & None & Direct & Off \\
Direct + Criteria & Spec-only & Direct & Off \\
Partitioned & None & Partitioned & Off \\
Partitioned + Mapper & Code-aware & Partitioned & Off \\
Partitioned + Critic & None & Partitioned & On \\
Full Pipeline & Code-aware & Partitioned & On \\
\bottomrule
\end{tabular}
\end{table}

Table~\ref{tab:arms} defines the six workflows. Direct, Direct + Criteria, Partitioned, and Full Pipeline ran in one experiment, and Partitioned + Mapper and Partitioned + Critic ran later on the same 87 instances and the same source snapshot. Both experiments processed the instances project by project and rotated the order of workflows within each project with a fixed random seed. Each workflow extracted its own requirements and, where applicable, built its own plan, so the comparison includes variation in extraction and planning. All calls of the agent and the judge requested NVIDIA Nemotron 3.5 Super VL 120B A12B with temperature 0. We analyze one saved review and one verified judgment per instance and workflow.

Each review could use at most 465 model responses. When a workflow omits a stage, the calls reserved for that stage can go to discovery, so the comparisons between workflows also reflect this reallocation. A response that fails validation of its structured output still counts against the limit. Token counts are the sums of input and output tokens recorded in the usage fields of the saved reviews. Cached input is included where the provider reports it as part of the input, and cached or reasoning subtotals are not added again. Judge tokens are counted separately.

After a review is saved, a separate LLM judge reads the issue text, the structured findings, and up to 12,000 characters of report prose when present. It decides whether the review describes the same underlying behavior, location, or mechanism as the target and returns the IDs of the matching findings. A review \emph{detects} the target if the judge matches at least one of its findings, and findings of all severities count. A correctly executed workflow can produce a valid report with zero findings, for example when its budget runs out before it gathers evidence, and such reports stay in the analysis. Next to detection we report whether the agent marked its own review as \emph{incomplete}. The agent sets this flag when requirements remain unchecked, a stage fails, or the call limit is exhausted. Findings that do not match the target can still be real defects, so finding counts say nothing about precision. All detection numbers in this paper come from this judge, which has not yet been compared with human labels.

\section{Results}
\label{sec:results}

\begin{figure}[t]
\centering
\includegraphics[width=0.8\textwidth]{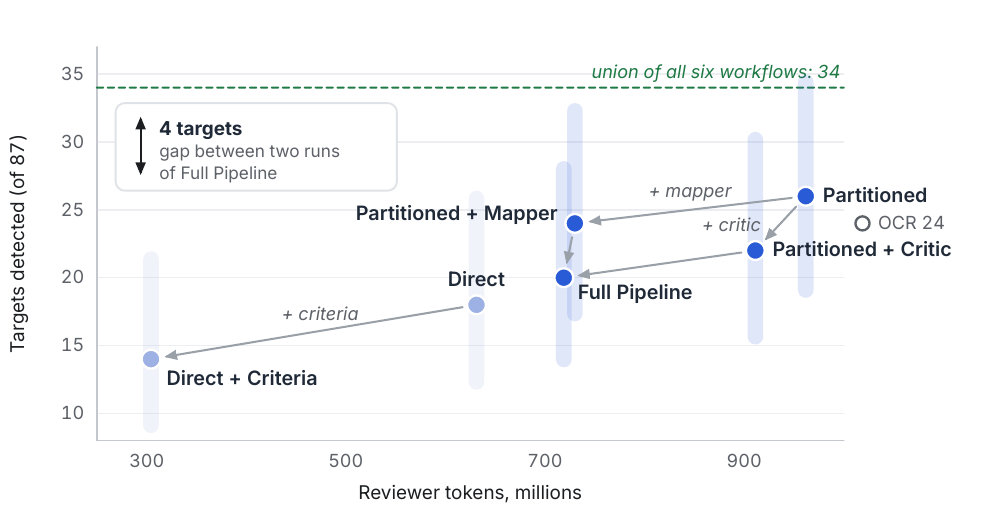}
\caption{Detected targets against the agent's token use on the same 87 instances. Each arrow adds one stage to a workflow, and the shaded bands are 95\% Wilson intervals. The inset marks the difference between two runs of Full Pipeline on the same base commits (Section~\ref{sec:sensitivity}), and the dashed line shows how many targets at least one of the six workflows detected. OCR is placed outside the token axis because its token use is not comparable. Token totals exclude the judge.}
\label{fig:arms}
\end{figure}

\begin{table}[t]
\caption{Results of the six workflows on 87 instances. Targets is the number of detected targets, Findings the number of findings in the final reports, and Incomplete the number of reviews that the agent marked incomplete; such reviews stay in the denominator and can still detect the target. Tokens are the sum of recorded input and output tokens.}
\label{tab:results}
\centering\small
\begin{tabular}{lrrrr}
\toprule
Workflow & Targets & Findings & Incomplete & Tokens (M) \\
\midrule
Direct & 18 & 930 & 43 & 631.21 \\
Direct + Criteria & 14 & 912 & 54 & 304.36 \\
Partitioned & 26 & 1,191 & 36 & 961.87 \\
Partitioned + Mapper & 24 & 1,031 & 50 & 729.99 \\
Partitioned + Critic & 22 & 917 & 47 & 911.23 \\
Full Pipeline & 20 & 1,014 & 57 & 718.89 \\
\bottomrule
\end{tabular}
\end{table}

Table~\ref{tab:results} and Figure~\ref{fig:arms} summarize the six workflows. Splitting the requirements among separate sessions gave the best detection. Partitioned detects 26 of 87 targets (29.9\%), against 18 (20.7\%) for Direct, a relative gain of 44\%. On individual instances it detects 13 targets that Direct misses and misses five that Direct detects. The exact two-sided McNemar test gives $p=0.096$ without correction for multiple comparisons, so we treat the 9.2-point difference as suggestive rather than established. Partitioned also has the fewest incomplete reviews (36/87) and the most findings (1,191), and it uses the most tokens. Eighteen of its 26 detections come from reviews that are not marked incomplete.

Specification-only criteria about halved the cost of direct review but did not improve detection. Direct + Criteria uses 48\% of the tokens of Direct and detects 14 targets, four fewer (three gained and seven lost, $p=0.34$), and it leaves more reviews incomplete (54 against 43).

Table~\ref{tab:ablation} separates the effects of the mapper and the critic on top of partitioned discovery. Each stage is added both with and without the other, on the same 87 instances and inputs, and each run extracts requirements and builds plans anew. The mapper makes partitioned review cheaper: it reduces token use by 24\% without the critic and by 21\% with it. The critic makes reports shorter: the median number of findings per instance in the final report drops by two without the mapper and by one with it. Neither stage improves detection. Adding the mapper gives two fewer detections at each critic setting, adding the critic gives four fewer at each mapper setting, and none of these paired differences is significant ($p \geq 0.29$). These differences are no larger than the difference between two runs of Full Pipeline on the same base commits, which detected 20 and 24 targets (Section~\ref{sec:sensitivity}). Every added stage also increases the number of incomplete reviews, by 7 to 14.

\begin{table}[t]
\caption{Effect of adding the mapper or the critic, paired on the same 87 instances. Detected shows the number of detected targets without and with the stage. A gain is a target detected only after adding the stage, a loss is a target detected only without it, and $p$ is the exact two-sided McNemar test. The last two columns show the change in the number of findings and of incomplete reviews. The last two rows use the same 87 Full Pipeline reviews.}
\label{tab:ablation}
\centering\small
\setlength{\tabcolsep}{5pt}
\begin{tabular}{@{}llcrrrrr@{}}
\toprule
& & \multicolumn{4}{c}{Targets} & \multicolumn{2}{c}{Change in totals} \\
\cmidrule(lr){3-6}\cmidrule(l){7-8}
Baseline workflow & Workflow with stage added & Detected & Gained & Lost & $p$ & Findings & Incomplete \\
\midrule
Partitioned & Partitioned + Mapper & $26 \to 24$ & 4 & 6 & 0.75 & $-160$ & $+14$ \\
Partitioned & Partitioned + Critic & $26 \to 22$ & 2 & 6 & 0.29 & $-274$ & $+11$ \\
Partitioned + Mapper & Full Pipeline & $24 \to 20$ & 3 & 7 & 0.34 & $-17$ & $+7$ \\
Partitioned + Critic & Full Pipeline & $22 \to 20$ & 2 & 4 & 0.69 & $+97$ & $+10$ \\
\bottomrule
\end{tabular}
\end{table}

The mapper still helps on individual instances where pointing the search to the right file decides the outcome. In instance \texttt{sqlfluff\_\_sqlfluff-3411}, the specification required the \texttt{sqlfluff parse} command to print a warning naming the selected SQL dialect when parsing errors occur. All four partitioned workflows extracted this requirement. In the Partitioned + Mapper run, the mapper suggested inspecting the CLI implementation in \texttt{src/sqlfluff/cli/commands.py}. The finding in the final report cited the condition at lines 1082 and 1083, which emits the warning only for \texttt{ansi}, and traced the message text to lines 190 to 198 of \texttt{formatters.py} in the same directory, where the dialect name is hard-coded. The judge matched this finding, and a similar finding from Full Pipeline, to the historical issue. The two partitioned workflows without the mapper missed this target.

The critic shortens the reports, and it rejects fewer candidates when the mapper is enabled. It rejected or merged 247 of 1,170 candidates (21.1\%) in Partitioned + Critic and 126 of 1,147 (11.0\%) in Full Pipeline, and it changed at least one candidate in 56 and 38 of 87 reviews, respectively. With the mapper enabled, the share of rejected or merged candidates was lower for 44 instances, higher for 23, and equal for 20. The critic asked to investigate further for only six candidates across the 174 reviews with the critic. All eight such reviews with no findings in the final report had candidates before the critic, and the critic kept none of them; two of these reviews still ended with a passing status. The lower rejection rate with the mapper suggests that its candidates are better supported by code. Whether the critic removed false or true findings requires human labels, which we do not have yet.

The workflows complement each other. At least one of the six workflows detected 34 of 87 targets (39.1\%), eight more than Partitioned alone. Eight targets are detected by all six workflows and 53 by none. This union is computed after the fact over 522 reviews, 287 of which are marked incomplete, and no single run achieves it. In total the saved reviews used 4.26 billion input and output tokens and produced 5,995 findings.

To compare with an existing reviewer of a different design, we also ran Open Code Review (OCR) 2.5.0 on the same 87 base commits and specifications. OCR is an open-source command-line reviewer built on the OpenCode coding agent (version 1.18.29). It gives separate agents the roles of a principal and a quality reviewer, and a parent agent runs their discussion and combines the results. We kept its native prompts and team configuration with step limits of 100 for the OpenCode build agent and 60 for the general agent, exported the source at the recorded commits into fresh workspaces, and requested the same model. OCR therefore shares the task inputs and the model with our workflows but has its own tools, step limits, and report format. All 87 OCR reports could be evaluated, and the same judge found the target in 24 of them (27.6\%), between Partitioned (26) and Full Pipeline (20). Partitioned and OCR detect only 13 targets in common, so each of them misses about half of the targets that the other detects.

\section{Sensitivity to the Code Version and the Specification}
\label{sec:sensitivity}
We first checked whether the agent reports violations that exist in the code rather than restating the specification. A separate paired experiment ran Full Pipeline twice for each instance with the same specification: on the base commit, which still contains the bug, and on a fixed recent commit of the default branch (HEAD), which the specification describes. HEAD was reviewed first, then the base. The same judge, with a prompt that does not depend on the code version, searched both reviews for the target. Across 87 pairs it found the target 24 times at the base and never at HEAD (Table~\ref{tab:head}). Total findings fell from 1,000 to 178, the median from eight to zero, and 47 HEAD reviews reported nothing. When the code matches the specification, the agent therefore reports few violations and does not report a bug that has already been fixed. HEAD also differs from the base in many changes besides the historical fix, so this comparison does not isolate the effect of the patch.

\begin{table}[t]
\caption{Full Pipeline on the base commit of each instance and on HEAD, 87 paired reviews.}
\label{tab:head}
\centering\small
\begin{tabular}{lrr}
\toprule
Measure & Base commit & HEAD \\
\midrule
Saved reviews & 87 & 87 \\
Detected targets & 24 & 0 \\
Findings & 1,000 & 178 \\
Zero-finding reviews & 7 & 47 \\
Median findings & 8 & 0 \\
\bottomrule
\end{tabular}
\end{table}

We then checked how detection depends on the wording of the specification, with the code version fixed. From the base reviews that had detected the target, we took seven instances and made independent edits of three kinds to the requirements related to the target: synonym rewordings, changed numeric literals, and added numeric constraints. Detection was stable: completed reviews kept the same outcome in 13 of 14 edits, namely six of seven synonym edits, all four literal edits, and all three added constraints. A numeric edit can change the contract or conflict with a nearby clause, while a synonym edit can change which requirements are extracted or investigated.

The findings behind these binary labels show more than the labels themselves. In one synonym edit, rewording which weather fields to copy kept a finding that the validator reads the same input name twice and does not enforce another required input. In another, the original review contained several matching findings about a missing variability model, while the reworded review discussed validation in nearby functions and did not detect the target; this can come from a change in coverage or from run-to-run variation. In one edit of a required width, two findings in the same review cited different widths, although the target was still detected. Interpreting a binary detection label therefore requires the exact evidence and the requirement behind each finding.

\section{Conclusion}
We built an LLM reviewer agent that checks a repository against a natural-language specification and compared six workflows of its pipeline on 87 SWE-bench instances. Splitting the requirements among separate sessions worked best: Partitioned detected the most targets (26/87 against 18/87 for a single session) and left the fewest reviews incomplete (36/87), at the highest token cost. The code-aware mapper cut token use by 21\% to 24\%, and the critic removed 11\% to 21\% of candidates and rejected fewer of them when the mapper was enabled. Neither stage improved detection, and both increased the number of incomplete reviews. Different workflows and Open Code Review detected partly different targets, and together the six workflows reached 34/87, so the workflows complement each other. On the code versions that the specifications describe, the agent did not report the fixed issues and produced far fewer findings, and detection mostly survived edits of the specification wording. Detection alone is not enough to compare such reviewers, because completion, the number of findings, and cost move in different directions across workflows. The effects of the mapper and the critic are as small as the difference between two runs of the same workflow, so repeated runs and human labels of finding correctness would make the comparison of individual stages more reliable.

\section*{Limitations}
The study covers 87 instances from six Python projects, selected by an LLM screen that checked whether the specification covers the known issue. The screen and the retrospective construction of specifications introduce selection and possible information leakage, and public repositories and issues may have appeared in model training data. The setup does not measure general review quality on arbitrary specifications.

Target detection is decided by an LLM judge that uses the same model as the reviewer agent and has not been validated against human labels. We also have no human-validated reference set covering every plausible defect, so we cannot measure precision or false positives, and we have not completed an independent annotation of the findings and the specification edits.

Each workflow has one stochastic run per instance, while controlled agent comparisons such as \citet{gabbasov2026agents} repeat the full task set. The six workflows also ran in two blocks and share a response ceiling whose unused allowance can move between stages. Two runs of the same workflow differed by four targets, which is as large as the component effects we report. Requirement extraction, plans, and token use vary between runs. These factors limit both the cost comparison and the attribution of differences to individual stages. OCR has a different interface, workflow, and step limits. The comparison with HEAD uses later states of the default branch that contain many changes besides the historical patch.

\section*{Ethical Considerations}
The experiments use open-source repositories and public historical issues. The study records whether a model associates a review with a target issue; it does not assess contributors or certify code as safe. Review reports can contain mistaken allegations or unsupported evidence, so maintainers should inspect the cited code before acting on them. Prompts sent to model providers should not contain secrets or non-public source unless the data owner allows it. Aggregate results can be shared without publishing raw request captures or provider credentials.

\bibliographystyle{unsrtnat}
\bibliography{references}

@inproceedings{jimenez2024swebench,
  title = {{SWE-bench}: Can Language Models Resolve Real-World {GitHub} Issues?},
  author = {Jimenez, Carlos E. and Yang, John and Wettig, Alexander and Yao, Shunyu and Pei, Kexin and Press, Ofir and Narasimhan, Karthik},
  booktitle = {International Conference on Learning Representations},
  year = {2024},
  url = {https://arxiv.org/abs/2310.06770}
}

@inproceedings{li2022codereviewer,
  title = {Automating Code Review Activities by Large-Scale Pre-training},
  author = {Li, Zhiyu and Lu, Shuai and Guo, Daya and Duan, Nan and Jannu, Shailesh and Jenks, Grant and Majumder, Deep and Green, Jared and Svyatkovskiy, Alexey and Fu, Shengyu and Sundaresan, Neel},
  booktitle = {Proceedings of the 30th ACM Joint European Software Engineering Conference and Symposium on the Foundations of Software Engineering},
  year = {2022},
  doi = {10.1145/3540250.3549081},
  url = {https://doi.org/10.1145/3540250.3549081}
}

@inproceedings{wang2025openhands,
  title = {{OpenHands}: An Open Platform for {AI} Software Developers as Generalist Agents},
  author = {Wang, Xingyao and Li, Boxuan and Song, Yufan and Xu, Frank F. and Tang, Xiangru and Zhuge, Mingchen and Pan, Jiayi and Song, Yueqi and Li, Bowen and Singh, Jaskirat and Tran, Hoang H. and Li, Fuqiang and Ma, Ren and Zheng, Mingzhang and Qian, Bill and Shao, Yanjun and Muennighoff, Niklas and Zhang, Yizhe and Hui, Binyuan and Lin, Junyang and Brennan, Robert and Peng, Hao and Ji, Heng and Neubig, Graham},
  booktitle = {International Conference on Learning Representations},
  year = {2025},
  url = {https://arxiv.org/abs/2407.16741}
}

@misc{marxocr,
  title = {Open Code Review, Release 2.5.0},
  author = {Marx, Spencer and {Open Code Review contributors}},
  year = {2026},
  url = {https://github.com/spencermarx/open-code-review/releases/tag/v2.5.0}
}

@misc{kumar2026sweprbench,
  title = {{SWE-PRBench}: Benchmarking {AI} Code Review Quality Against Pull Request Feedback},
  author = {Kumar, Deepak},
  year = {2026},
  note = {arXiv:2603.26130},
  url = {https://arxiv.org/abs/2603.26130}
}

@misc{pereira2026crbench,
  title = {{CR-Bench-v2}: Evaluating the Real-World Utility of {AI} Code Review Agents},
  author = {Pereira, Kristen and Sinha, Neelabh and Ghosh, Rajat and Dutta, Debojyoti},
  year = {2026},
  note = {arXiv:2611.02566},
  url = {https://arxiv.org/abs/2611.02566}
}

@misc{li2026active,
  title = {{Active-SWE}: Benchmarking Coding Agents for Proactive Bug Fixing without Issue Reports},
  author = {Haobin Li and Ping Deng and Weizhong Qian and Liang Jiang and Zhenyu Huang and Mouxing Yang and Xi Peng},
  year = {2026},
  note = {arXiv:2608.04682},
  url = {https://arxiv.org/abs/2608.04682}
}

@misc{lieret2026sweep,
  title = {{SWE-sweep}: Can Agents Autonomously Find and Fix Bugs?},
  author = {Kilian Lieret and Jeffrey Jian Ma and Rahul Kindi and Yuxiang Wei and Jeremy Ma and Sten Sootla and Parth Thakkar and Chao Beyond Zhou and Pengcheng Yin and Rui Hou and Ofir Press and John Yang},
  year = {2026},
  note = {arXiv:2611.35250},
  url = {https://arxiv.org/abs/2611.35250}
}

@misc{feng2026codit,
  title = {{Codit-Bench} - Can Large Language Models Find Bugs in Code Auditing?},
  author = {Yuesong Feng and Zheng Zhang and Haoran Ding and Zhaoguo Wang},
  year = {2026},
  note = {arXiv:2612.01110},
  url = {https://arxiv.org/abs/2612.01110}
}

@inproceedings{zheng2025rfcaudit,
  title = {{RFCAudit}: {AI} Agent for Auditing Protocol Implementations Against {RFC} Specifications},
  author = {Mingwei Zheng and Chengpeng Wang and Xuwei Liu and Jinyao Guo and Shiwei Feng and Xiangyu Zhang},
  booktitle = {40th IEEE/ACM International Conference on Automated Software Engineering (ASE)},
  year = {2025},
  doi = {10.1109/ASE63991.2025.00105},
  url = {https://doi.org/10.1109/ASE63991.2025.00105}
}

@misc{zhou2026static,
  title = {{LLM}-Based Static Verification of Code Against Natural-Language Requirements: An Industrial Experience Report},
  author = {Zhi Quan Zhou and Dave Towey and Tsong Yueh Chen},
  year = {2026},
  note = {arXiv:2605.17926},
  url = {https://arxiv.org/abs/2605.17926}
}

@inproceedings{wang2025sgcr,
  title = {{SGCR}: A Specification-Grounded Framework for Trustworthy {LLM} Code Review},
  author = {Kai Wang and Bingcheng Mao and Shuai Jia and Yujie Ding and Dongming Han and Tianyi Ma and Bin Cao},
  booktitle = {40th IEEE/ACM International Conference on Automated Software Engineering (ASE)},
  pages = {3778--3783},
  year = {2025},
  doi = {10.1109/ASE63991.2025.00315},
  url = {https://arxiv.org/abs/2512.17540}
}

@misc{li2026opencodereview,
  title = {{OpenCodeReview}: Determinism over Non-Determinism for Cost-Effective Agent-Based Code Review},
  author = {Zhengfeng Li and Lei Zhang and Xianwei Wu and Zhengqi Zhuang and Yingjie Xu and Boge Wang and Shaofei Zhu and Chuan Wang and Peng Zhao and Xinyu Zheng and Guoping Rong},
  year = {2026},
  note = {arXiv:2608.09290},
  url = {https://arxiv.org/abs/2608.09290}
}

@inproceedings{guo2025repoaudit,
  title = {{RepoAudit}: An Autonomous {LLM}-Agent for Repository-Level Code Auditing},
  author = {Jinyao Guo and Chengpeng Wang and Xiangzhe Xu and Zian Su and Xiangyu Zhang},
  booktitle = {Proceedings of the 42nd International Conference on Machine Learning},
  pages = {21083--21100},
  year = {2025},
  url = {https://proceedings.mlr.press/v267/guo25n.html}
}

@inproceedings{qiu2026adversarial,
  title = {Adversarial Review: Structured Disagreement for Grounded Agentic Code Review},
  author = {Eric S. Qiu and Joyce Gill},
  booktitle = {ICML Workshop on Deep Learning for Code (DL4C)},
  year = {2026},
  url = {https://arxiv.org/abs/2608.18167}
}

@inproceedings{gabbasov2026agents,
  title = {Comparative Study of {AI} Agent Architecture Efficiency in Table Processing Tasks},
  author = {Timur Gabbasov and Aleksandr Sandalov and Aleksandr Maksimov and Maria Khodorchenko and Nikolay Alekseevich Butakov},
  booktitle = {Proceedings of the Workshop on Document Intelligence and Understanding (DocInsights)},
  pages = {400--408},
  year = {2026},
  publisher = {Association for Computational Linguistics},
  doi = {10.18653/2026.docinsights-1.27},
  url = {https://aclanthology.org/2026.docinsights-1.27/}
}

@inproceedings{butakov2026slideguard,
  title = {{SlideGuard}: {AI}-Driven Evaluation of Graduate Student Presentation Materials},
  author = {Nikolay Alekseevich Butakov and Maria Khodorchenko and Nikita Mazein and Daniil Gareev and Yuri Falevskiy and Georgii Konev and Denis Nasonov},
  booktitle = {Proceedings of the 64th Annual Meeting of the Association for Computational Linguistics (Volume 3: System Demonstrations)},
  pages = {785--793},
  year = {2026},
  publisher = {Association for Computational Linguistics},
  doi = {10.18653/v1/2026.acl-demo.77},
  url = {https://aclanthology.org/2026.acl-demo.77/}
}

\appendix
\section{Instances and Paired Comparisons}
\label{app:cohort}
The 87 instances come from pvlib (24), Astroid (20), pydicom (19), SQLFluff (12), PyVista (8), and marshmallow (4). Two pairs of instances share an issue: \texttt{pvlib\_\_pvlib-python-1469} and \texttt{1478}, and \texttt{pylint-dev\_\_astroid-1959} and \texttt{1962}. Each workflow has one verified judgment per instance. In Table~\ref{tab:paired}, Both is the number of targets detected by both workflows, a gain is a target detected only by the second workflow, a loss is a target detected only by the first, and $p$ is the exact two-sided McNemar test without correction for multiple comparisons.

\begin{table}[!ht]
\caption{Paired detection of targets for selected pairs of workflows.}
\label{tab:paired}
\centering\small
\setlength{\tabcolsep}{4pt}
\begin{tabular}{@{}llrrrr@{}}
\toprule
From & To & Both & Gain & Loss & $p$ \\
\midrule
Direct & Direct + Criteria & 11 & 3 & 7 & 0.34 \\
Direct & Partitioned & 13 & 13 & 5 & 0.096 \\
Direct & Full Pipeline & 13 & 7 & 5 & 0.77 \\
Partitioned & Partitioned + Mapper & 20 & 4 & 6 & 0.75 \\
Partitioned & Partitioned + Critic & 20 & 2 & 6 & 0.29 \\
Partitioned & Full Pipeline & 18 & 2 & 8 & 0.11 \\
Partitioned + Mapper & Full Pipeline & 17 & 3 & 7 & 0.34 \\
Partitioned + Critic & Full Pipeline & 18 & 2 & 4 & 0.69 \\
\bottomrule
\end{tabular}
\end{table}

\end{document}